\documentclass[10pt,a4paper]{article}

\usepackage[utf8]{inputenc}
\usepackage{amsmath,amssymb,pdfpages,geometry,nicematrix,graphbox,graphicx,placeins, mathtools, tikz-cd, upgreek, booktabs, multirow, siunitx} 
\usepackage[hidelinks]{hyperref}
\usepackage{appendix}
\usepackage{float}
\usepackage{authblk}

\usepackage{microtype}

\usepackage[labelfont=bf]{caption}
\usepackage{pgfplotstable}
\pgfplotsset{compat=1.17}

\usepackage[style=nature,articletitle=true,doi=true,isbn=false,url=false,eprint=false,maxbibnames=99]{biblatex}
\renewcommand{\vec}[1]{\mathrm{\mathbf{#1}}}
\newcommand{\angstrom}{\textup{\AA}{}}

\begin{document}

\title{Single particle X-ray scattering without hit selection}

\author{Steffen Schultze}
\author{Helmut Grubmüller}
\affil{Max Planck Institute for Multidisciplinary Sciences, \\ Am Fassberg 11, 37077 Göttingen, Germany \\ Email: \url{hgrubmu@mpinat.mpg.de}}

\date{\today}

\maketitle

\begin{abstract}
\noindent
Single-particle X-ray scattering experiments using X-ray free electron lasers suffer from exceedingly low hit rates of a few percent or lower. Current analysis approaches rely on selecting the hits from the remaining misses which only contain the substantial background noise. Particularly for small specimens like proteins, this background noise renders hit selection challenging to impossible.
Applying Bayesian inference to simulated data, we show that hit selection can be circumvented altogether. Instead, our approach determines the electron density from all recorded images using a likelihood that averages over the signal strength of each image, from a central hit to a complete miss.
\end{abstract}

\section*{Introduction}
\begin{figure}
    \centering
    \includegraphics[width=\textwidth]{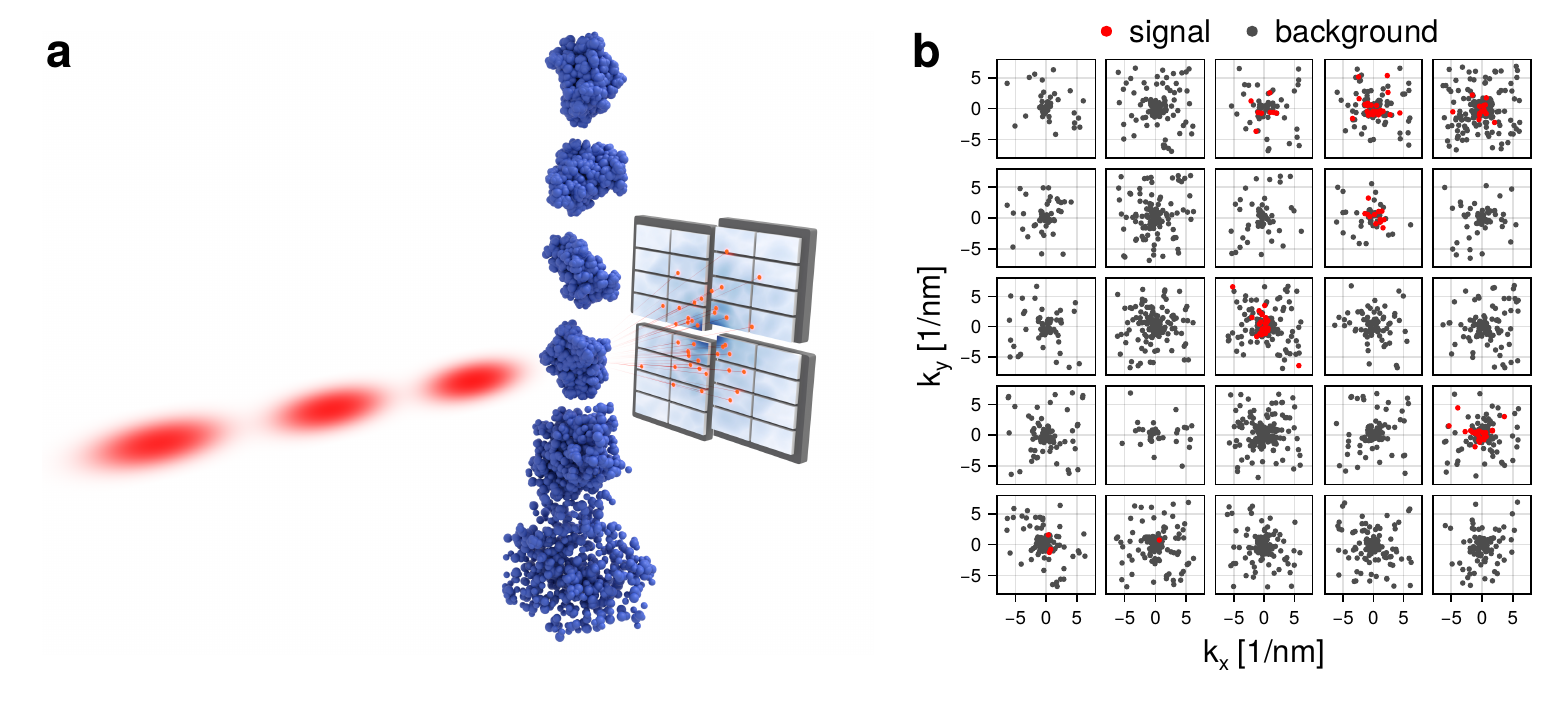}
    \caption{Single molecule scattering experiment. \textbf{a} Ultrashort incoming X-ray pulses intersect a stream of target molecules, and the scattered photons (red dots) are recorded on a detector. \textbf{b} Exemplary simulated low hit-rate images for the protein lysozyme ($s = 0.1$). Each shot yields an image, but most are `misses', containing only noise photons. }
    \label{fig: introexperiment}
\end{figure}

X-ray free-electron lasers (XFELs) generate high-intensity X-ray pulses of femtosecond duration, enabling scattering experiments on single particles that promise electron density determination at near-atomic spatial and femtosecond temporal resolution \cite{hajdu_single-molecule_2000, huldt_diffraction_2003, gaffney_imaging_2007, miao_beyond_2015, chapman_x-ray_2019}.
In a typical setup (Fig.~\ref{fig: introexperiment}a), sample particles are exposed to high-intensity X-ray pulses, and for each pulse the resulting scattering image is recorded on a detector.
Because each pulse lasts only a few femtoseconds, the scattering outruns the destruction of the sample, which is therefore imaged essentially free of radiation damage, a principle known as `diffraction before destruction' \cite{neutze_potential_2000, chapman_diffraction_2014}.

Determining an electron density from the typically millions of recorded images faces three main challenges, all of which become more severe with decreasing particle size.
First, and most fundamentally, each particle enters the beam in a random and unknown orientation, such that the structure can only be obtained by combining the information from many images whose relative orientations are unknown.
Second, the scattering signal is weak. Whereas large specimens such as viruses scatter many thousands of photons, for single proteins only about $10$ to $100$ coherently scattered photons \emph{per image} are recorded by the detector. 
Because additionally a similar number of background photons are recorded, the orientation of an individual image becomes increasingly difficult to infer.

To address these first two challenges, a wide range of specialized analysis methods have been developed. These include orientation determination by expectation maximization or Bayesian approaches \cite{shneerson_crystallography_2008, loh_reconstruction_2009, walczak_bayesian_2014, kassemeyer_optimal_2013, elser_three-dimensional_2011, tegze_atomic_2012, flamant_expansion-maximization-compression_2016, ayyer_dragonfly_2016}, manifold embedding \cite{fung_structure_2009, schwander_symmetries_2012, giannakis_symmetries_2012, winter_enhancing_2016}, and orientation-invariant photon correlations \cite{saldin_structure_2009, saldin_reconstructing_2011, saldin_beyond_2010, saldin_new_2011, saldin_structure_2010, starodub_single-particle_2012, kurta_correlations_2017, donatelli_iterative_2015, von_ardenne_structure_2018}, typically combined with phase retrieval \cite{elser_searching_2007, luke_relaxed_2004}.
These methods have enabled electron density determination from XFEL single-particle imaging for specimens ranging from nanocrystals \cite{schlichting_serial_2015, chapman_structure_2017, oda_time-resolved_2021, tenboer_time-resolved_2014} to entire viruses \cite{seibert_single_2011, ekeberg_three-dimensional_2015, hosseinizadeh_high-resolution_2014}.
To extend electron density determination to the low photon counts expected for single proteins, where the orientation of an individual image is poorly defined, we have recently developed a Bayesian approach that avoids determining the orientation of each image altogether \cite{schultze_bayesian_2024, schultze_structure_2025}.
Instead, the orientations are treated as unknown parameters and integrated out, such that the likelihood of the data is computed by averaging over all possible orientations.

Nearly all of these methods, including our own so far, operate on a pre-selected subset of hits, that is, images in which a particle was actually present in the X-ray pulse.
Obtaining this subset constitutes the third challenge.
Because the X-ray focus is only about a micrometer in size, sample delivery typically succeeds for only a few percent of the pulses \cite{sun_current_2018,rose_single-particle_2018,sobolev_megahertz_2020,shi_evaluation_2019,ekeberg_observation_2024}, such that the vast majority of images are `misses', containing only background photons (Fig.~\ref{fig: introexperiment}b).
For large specimens, the strong scattering signal renders separating the hits from the misses comparatively straightforward. 
This hit selection is performed either as a separate step preceding the structure determination \cite{barty_cheetah_2014, andreasson_automated_2014, yoon_unsupervised_2011,wang_specklenn_2023,cruz-chu_selecting_2021,zimmermann_deep_2019,shi_evaluation_2019,bobkov_sorting_2015}, or alongside it \cite{zhuang_unsupervised_2022,ayyer_3d_2021}.
For smaller specimens, however, as the number of signal photons approaches that of the background, hits and misses become increasingly difficult to distinguish.
As the example in Fig.~\ref{fig: introexperiment}b illustrates, the misses (black dots only) are then nearly indistinguishable from the hits containing coherently scattered photons (red dots), and established hit selection methods become unreliable or fail.
Moreover, due to the continuous beam profile, there is no sharp boundary between hits and misses.

Here, we show that hit selection can be avoided altogether by treating hits and misses on an equal footing.
To this end, we extend our Bayesian inference framework such that, in addition to the orientations, it also averages over the unknown signal strength of each image, which includes the case of an empty image.
As a result, electron density determination no longer depends on an error-prone hit selection step, and the full set of recorded images can be used directly.
We demonstrate this approach on synthetic scattering images for the lysozyme protein \cite{kuroki_covalent_1993-1} at hit rates down to $2\%$.

\section*{Results and Discussion}
\subsection*{Bayesian formalism}
We aim to determine the molecular electron density $\rho$ from the \emph{full} set of recorded scattering images $\mathcal I$, of which only a small and unknown fraction contains a scattering signal from the sample.
Rather than classifying each image as hit or miss, we account for this uncertainty within the forward model and likelihood function, and consider the Bayesian posterior probability $P(\rho\,|\,\mathcal I)$ of $\rho$ given all images.
By Bayes' theorem, this posterior is, up to normalization, given by the likelihood $P(\mathcal I\,|\,\rho)$ of the images given $\rho$ and the prior $P(\rho)$,
\begin{equation}
    P(\rho\,|\,\mathcal I) \propto P(\mathcal I \,|\, \rho) P(\rho).
\end{equation}
Because the images are independent events, the likelihood factorizes into a product over all $N$ images,
\begin{equation}
    P(\mathcal I \,|\, \rho) = \prod_{j=1}^N P(\vec k_1^{(j)}, \dots, \vec k_{n_j}^{(j)} \,|\, \rho),
\end{equation}
where image $j$ is described by the scattering vectors $\vec k_1^{(j)}, \dots, \vec k_{n_j}^{(j)}$ of its $n_j$ detected photons.
As this product runs over all hits and misses alike, the single-image likelihood $P(\vec k_1, \dots, \vec k_n \,|\, \rho)$ therefore has to describe both cases.
To derive it, we specify a forward model of how each image is generated, extending our previous model for single-molecule scattering experiments \cite{schultze_bayesian_2024} to account for hits and misses, and then marginalize over all quantities of this model (nuisance parameters) that are unknown for each individual image.

\subsection*{Forward model and likelihood}
In this forward model, for each pulse an attempt is made to insert a single molecule into the beam.
The molecule is placed at a random position $\vec r = (x, y) \sim \mathcal N(0, \sigma_{\vec r})$ within the plane orthogonal to the beam direction, and with a random, uniformly distributed orientation $\vec R \in \mathrm{SO}(3)$.
At this position, the molecule experiences the pulse intensity $I_0 \exp(-\vec r^2/(2\sigma_I^2))$ given by the Gaussian beam profile centered at $(x,y) = (0,0)$, where the overall pulse intensity $I_0$ varies randomly between pulses and is assumed to be Gamma distributed with parameters $\alpha = \beta = 4$ \cite{yun_coherence_2019,saldin_statistical_1998,ayvazyan_first_2006}.
Here and in the following, we omit proportionality constants such as the incident photon flux and the electron scattering cross section, such that $I_0$ is a dimensionless quantity with mean $\langle I_0 \rangle = 1$, and instead normalize the resulting distributions to match the correct photon counts.
Although $I_0$ can in principle be measured, we treat it as unknown here, because it can be marginalized analytically at no additional computational cost, as shown below.

Whether an image is a hit or a miss is therefore described by the relative intensity $\eta = \exp(-\vec r^2/(2\sigma_I^2))$, ranging from $\eta = 0$ for misses to $\eta = 1$ for central hits.
From the Gaussian distributions of the particle position and the beam profile, its distribution follows as $p(\eta) = s \eta^{s-1}$ with $s = \sigma_I^2/\sigma_{\vec r}^2$ (to see this, write $\lVert \vec r \rVert^2 = -2\sigma_{\vec r}^2 \log u$ with $u \sim \mathcal U(0, 1)$, which implies $\eta = u^{1/s}$ and thus $p(\eta) = \mathrm d u / \mathrm d \eta = s \eta^{s-1}$).
The parameter $s$ thus directly controls the hit rate; for instance, the fraction of images in which the relative intensity exceeds a given threshold $\eta_c$ is $P(\eta > \eta_c) = 1 - \eta_c^{s}$.

Given the orientation $\vec R$ and relative intensity $\eta$ of the particle, the scattered photons are described by the intensity function
\begin{equation} \label{eq: intensity function without eta}
    I(\vec k; \rho, \vec R, \eta) = \eta \lvert\hat\rho(\vec R \vec k)\rvert^2
     + B(\vec k),
\end{equation}
such that $I_0 I(\vec k; \rho, \vec R, \eta)\,\mathrm d\vec k$ is the expected number of photons scattered into the surface element $\mathrm d\vec k$ of the Ewald sphere.
In line with our previous approach \cite{schultze_bayesian_2024}, this intensity function includes the signal photons from coherent scattering on the sample, given by the squared absolute value of the Fourier transform of the rotated electron density $\lvert\hat\rho(\vec R \vec k)\rvert^2$, and background noise $B(\vec k)$, here modelled by a published empirical background profile \cite{rafie-zinedine_coaxial_2025}.
Finally, each scattered photon is recorded with probability given by the detector efficiency $p_\mathrm{d}(\vec k)$, which accounts for the detector geometry and, in particular, its incomplete coverage of the Ewald sphere.

Following this forward model, the single-image likelihood is obtained by marginalizing over the three nuisance parameters, the relative intensity $\eta$, the orientation $\vec R$, and the pulse intensity $I_0$, each weighted by its distribution as specified above,
\begin{equation} \label{eq: marginal single-image likelihood}
    P(\vec k_1, \dots, \vec k_n \,|\, \rho)
    = \int_0^1 \mathrm{d}\eta \, p(\eta) \!\int_{\mathrm{SO}(3)} \!\!\mathrm{d}\vec R \! \int_0^\infty \mathrm{d}I_0 \,\, \Gamma(I_0 \,|\, \alpha, \beta) \, P(\vec k_1, \dots, \vec k_n \,|\, \rho, \vec R, \eta, I_0).
\end{equation}
Here, $P(\vec k_1, \dots, \vec k_n \,|\, \rho, \vec R, \eta, I_0)$ is the conditional likelihood for fixed $\eta$, $\vec R$, and $I_0$, which follows from the Poisson statistics of the detected photons as
\begin{equation} \label{eq: conditional single-image likelihood without eta}
        P(\vec k_1, \dots, \vec k_n \,|\, \rho, \vec R, \eta, I_0)
        \propto I_0^n \exp\!\left(-I_0 \int_E \mathrm d \vec k \, p_\mathrm{d}(\vec k) I(\vec k; \rho, \vec R, \eta)\right) \prod_{i=1}^n I(\vec k_i; \rho, \vec R, \eta),
\end{equation}
where the integral over the Ewald sphere $E$ yields the expected number of detected photons per unit pulse intensity.
As described in the Methods section, the integral over $I_0$ in Eq.~\eqref{eq: marginal single-image likelihood} was solved analytically, and the remaining integrals over $\eta$ and $\vec R$ were calculated numerically. 

\subsection*{Proof-of-principle application}
\begin{figure}[p]
    \includegraphics[width=\textwidth]{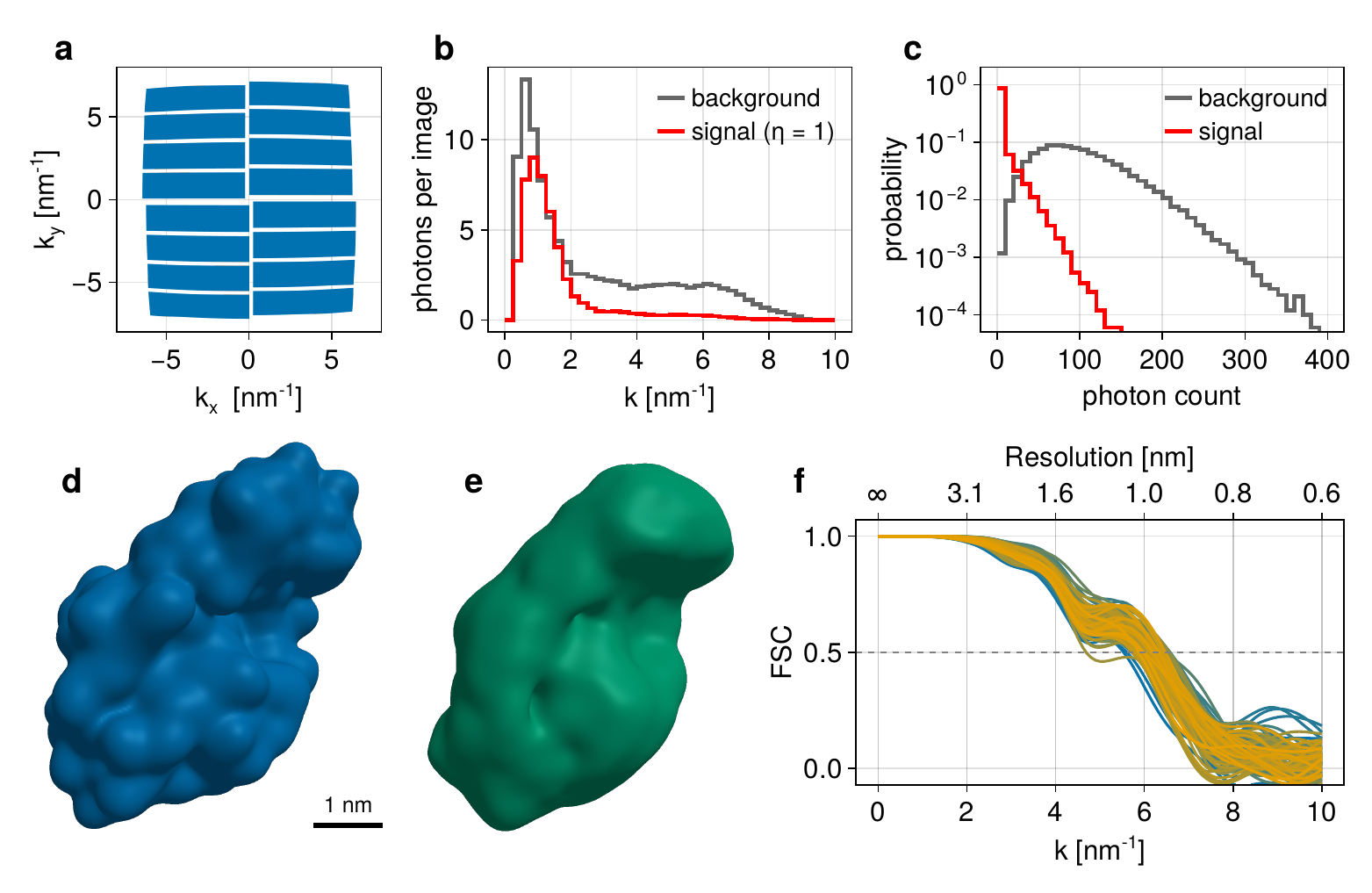}
    \caption{Electron density determination at low hit rate. \textbf{a} Detector geometry used for the simulation. Note that the apparent curvature is due to the projection onto the Ewald sphere. \textbf{b} Radial distribution of background and signal photons, the latter for central hits ($\eta = 1$). \textbf{c} Distribution of the number of signal and background photons per image; generated from a sample of $10^5$ images. \textbf{d} Ground-truth electron density of lysozyme, smoothed by convolution with a gaussian kernel of $\sigma = 1.5\,\angstrom$ for visualization. \textbf{e} Average posterior electron density. \textbf{f} Fourier shell correlation between posterior density and ground-truth for one-hundred posterior samples and their average.}
    \label{fig: figure2}
\end{figure}

To test our approach, and to allow comparison with previous approaches \cite{schultze_bayesian_2024,schultze_structure_2025}, we chose lysozyme \cite{kuroki_covalent_1993-1}, a protein with $1300$ heavy atoms, as a test system (Fig.~\ref{fig: figure2}). Using its electron density from the PDB~\cite{berman_protein_2000} as ground truth, we generated synthetic scattering images from the forward model described above.
The detector geometry (Fig.~\ref{fig: figure2}a) was modelled after the AGIPD~\cite{allahgholi_adaptive_2019}, with a maximum scattering vector of about $6\,\mathrm{nm}^{-1}$ at the detector edges, corresponding to a resolution of about $2\pi/k \approx 1\,\mathrm{nm}$.
Signal and background intensities (Fig.~\ref{fig: figure2}b) were normalized such that a central hit ($\eta = 1$) yielded on average $46$ detected signal photons and $100$ background photons (Fig.~\ref{fig: figure2}c).
This signal level corresponds to an assumed intensity of $10^{12}$ photons per pulse with a beam diameter of $1\,\mathrm{\text{\textmu} m}$ at a wavelength of $\lambda = 2.5\,\angstrom$~\cite{hantke_condor_2016,von_ardenne_structure_2018}. 
The background level was chosen in line with recent estimates~\cite{you_impact_2025}.

As the hit rate is typically not known in experiments, we considered hit-rate parameters from $s = 0.01$ to $s = 1$. Defining hits as images with $\eta > 1/10$, this corresponds to expected hit rates $1 - 10^{-s}$ between $2\%$ and $90\%$.
For each value of $s$, we generated three independent sets of $10^7$ images.
From these and from subsets of them with as few as $10$ images, we determined electron densities represented by $200$ Gaussian beads by sampling the posterior with thermostatted Hamiltonian dynamics.
The hit-rate parameter $s$ was assumed to be unknown and therefore sampled jointly with the electron density.

As an example, Fig.~\ref{fig: figure2}d,e compares the ground truth to the resulting averaged posterior electron density for $s = 0.1$ and $10^7$ images.
The overall shape of the molecule is recovered well. The hit-rate parameter was also recovered, with a posterior mean of $s \approx 0.102$, almost exactly matching the ground-truth value.
To quantify the achieved resolution, we calculated Fourier shell correlation (FSC) curves~\cite{van_heel_fourier_2005} between the posterior samples and the ground truth (Fig.~\ref{fig: figure2}f).
Using the conservative threshold of $0.5$, an average resolution of about $1\,\mathrm{nm}$ is achieved, which is close to the resolution limit imposed by the detector edges. 
The detector, however, is not the actual limiting factor here, as is apparent from the scaling analysis shown below.

\begin{figure}[p]
    \begin{center}
        \includegraphics[width=\textwidth]{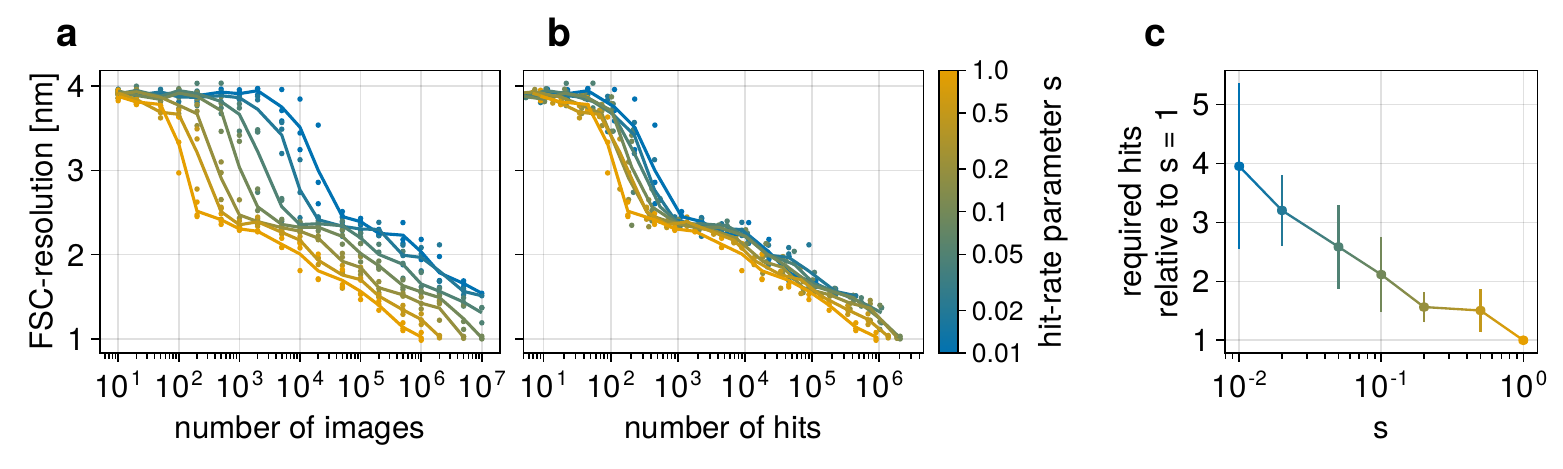}
    \end{center}
    \caption{Scaling analysis for the hit-rate parameter $s$. Achieved FSC resolution for hit-rate parameters from $s = 0.01$ to $s = 1$ as a function of \textbf{a} the number of images and \textbf{b} the number of hits, defined here as the number of images with $\eta > 1/10$, that is, $N_\mathrm{hits} = (1 - 10^{-s}) N_\mathrm{images}$. \textbf{c} Relative number of hits required to reach the same resolution as for $s = 1$ (mean $\pm$ standard deviation; see Methods).}
    \label{fig: scaling}
\end{figure}

Fig.~\ref{fig: scaling}a summarizes the FSC resolutions of all runs as a function of the number of images.
For all hit rates, the resolution generally improved with increasing number of images.
At a given number of images, lower hit rates yielded worse resolutions, as expected from the smaller number of hits.
Beyond this trivial effect due to the reduction in the number of hits, one might expect lower hit rates to further reduce the resolution, since each hit is accompanied by more misses that contribute only noise.
To test this expectation, Fig.~\ref{fig: scaling}b shows the same resolutions as a function of the expected number of hits, $N_\mathrm{hits} = (1 - 10^{-s}) N_\mathrm{images}$.
Unlike the hit-rate parameter $s$ itself, this quantity directly counts the images with $\eta > 1/10$, which contain on average at least about $5$ signal photons.
As can be seen, at any given number of hits, the resolution appears to slightly improve overall with increasing $s$, confirming the expectation.
To quantify this effect, we determined for each $s$ the number of hits required to reach the same resolution as for $s = 1$ (Fig.~\ref{fig: scaling}c; see Methods).
This number increased gradually with decreasing hit rate, to about four times that for $s = 1$ at the lowest hit rate of $2\%$ ($s = 0.01$).
Lower hit rates thus require somewhat more hits, but this additional cost remains moderate compared to the much larger increase in the number of images that already results from the lower hit rate itself.


\section*{Conclusion}
We have shown that hit selection can be circumvented in electron density determination from single-particle X-ray scattering images, using a Bayesian approach that treats hits and misses on an equal footing. 
Instead of classifying images, all recorded images are used, each of which may be anything from a central hit to a complete miss.
In a proof-of-principle application, the electron density of a small protein was determined from simulated scattering images at low photon counts and high background levels for hit rates down to about $2\%$, while the hit rate itself was successfully inferred jointly with the density.
Lower hit rates required more hits to reach the same resolution, up to about four times as many at a hit rate of $2\%$, indicating that the additional misses come at a cost beyond reducing the number of hits.

The hit rates considered here, between about $2\%$ and $90\%$, extend down to realistic low hit rates reported for single-particle imaging experiments, which are typically a few percent or lower~\cite{rose_single-particle_2018,sobolev_megahertz_2020,shi_evaluation_2019,ekeberg_observation_2024}.
Notably, experimentally reported hit rates include only images identified by hit selection, whereas weak hits, for example from particles at the edge of the beam, may remain undetected. In contrast, our approach makes use of these weak hits as well, such that the effective hit rate may in practice be higher.

Whereas the hit rate was inferred jointly with the electron density, we have here assumed the background noise model $B(\vec k)$ to be known.
In practice, our approach would also allow for the joint inference of the background and the electron density, which we expect to be comparatively straightforward, as the large number of misses provides images containing only background photons.
Furthermore, we have assumed the parameters $\alpha$ and $\beta$ of the pulse intensity distribution as well as the overall mean intensity to be known.
These may likewise be inferred jointly with the electron density. As the mean intensity and the hit rate both affect the overall photon counts, this joint inference is likely more challenging, but we nevertheless expect it to be feasible.
More generally, the Bayesian framework can be extended to include further experimental challenges and uncertainties, such as more complex noise models, multiple hits per image, or structural heterogeneity, as required for future applications to experimental data.

As the likelihood has to be evaluated for every recorded image, including the misses, our approach is computationally demanding. For example, the run with $10^7$ images shown in Fig.~\ref{fig: figure2} took about $10$ GPU-days (Nvidia RTX 4070 Ti Super). However, since the likelihood factorizes over images, its evaluation is ideally parallelizable, such that the computation time can be reduced in direct proportion to the number of available GPUs.

Our results suggest that structural information may be obtained from XFEL scattering experiments on specimens that have so far been considered too small for reliable hit selection at realistic signal-to-noise levels.
Beyond X-ray scattering, similar challenges arise in cryogenic electron microscopy (cryo-EM), where reliable and automated particle picking remains one of the main limitations; the ideas presented here may therefore also be applicable there.

\section*{Methods}
\subsection*{Structure representation and prior}
The electron density $\rho$ was parameterized as a superposition of $n$ identical Gaussian beads of common width $\sigma$ at positions $\vec y_1, \dots, \vec y_n$,
\begin{equation}
    \rho(\vec r) = \frac{1}{n \left(\sigma\sqrt{2\pi}\right)^{\mkern-2mu 3}} \sum_{i=1}^n \exp \left(-\frac1{2\sigma^2}\lVert \vec r - \vec y_i\rVert^2\right).
\end{equation}
We here used $n = 200$ beads.
The prior for the Gaussian bead positions $\vec y_i$ consisted of a flat-top Gaussian and a penalty on beads distant from the remaining density,
\begin{equation}
    \log P_\mathrm{conf}(\vec y_{1..n}) = -\sum_{i=1}^n\frac{1}{2\sigma_\mathrm{c}^2} \max\bigl(0, \lVert \vec y_i \rVert - r_0\bigr)^2 - \sum_{i=1}^n \varepsilon_\mathrm{nn} \max\bigl(0, d^{(m_\mathrm{nn})}_i - d_\mathrm{nn}\bigr)^2,
\end{equation}
where $d^{(m_\mathrm{nn})}_i$ denotes the distance of bead $i$ to its $m_\mathrm{nn}$-th nearest neighbor, such that the second term requires each bead to have at least $m_\mathrm{nn}$ neighbors within the distance $d_\mathrm{nn}$. We here used $r_0 = 25\,\angstrom$, $\sigma_\mathrm{c} = 5\,\angstrom$, $\varepsilon_\mathrm{nn} = 0.5\,\angstrom^{-2}$, $m_\mathrm{nn} = 30$, and $d_\mathrm{nn} = 15\,\angstrom$. The bead width $\sigma$ was inferred jointly with the bead positions, using a log-normal prior, $\log(\sigma/\angstrom) \sim \mathcal N (0, (\log 2)^2)$, that is, a median of $1\,\angstrom$ with a spread of a factor of two.
For the hit-rate parameter $s$, we assumed a log-normal prior, $\log s \sim \mathcal N(\log 10^{-2}, (\log 10)^2)$, that is, a median of $10^{-2}$ with a spread of one order of magnitude.

\subsection*{Sampling}
The posterior was sampled with Hamiltonian dynamics coupled to the Bussi--Donadio--Parrinello stochastic velocity-rescaling thermostat~\cite{bussi_canonical_2007}. To this end, the Gaussian bead positions $\vec y_{1..n}$, the bead width $\sigma$, and the hit parameter $s$ were combined into a parameter vector $\vec x$ with conjugate momenta $\vec p$ and unit masses, governed by the Hamiltonian
\begin{equation}
  H_T(\vec x, \vec p) = -\frac{1}{T}\log P(\mathcal I \mid \rho_{\vec x}, s_{\vec x}) - \log P(\rho_{\vec x}, s_{\vec x}) + \tfrac12 \lVert \vec p \rVert^2,
\end{equation}
where $\rho_{\vec x}$ and $s_{\vec x}$ denote the electron density and hit parameter defined by $\vec x$.
The potential energy is thus the negative log-posterior, with the likelihood tempered by a temperature $T$.
The equations of motion were integrated with a velocity Verlet scheme. 
Separate thermostats were applied to the bead positions, the bead width, and the hit parameter. After each integration step, each thermostat rescaled the respective momenta such that their kinetic energy relaxed stochastically towards its canonical distribution, with relaxation time $\tau = 1$.
The center of mass of the density was fixed at zero by projecting the corresponding components out of the gradient and the momenta.

All runs were initialized with randomly placed beads and started with an annealing phase, in which the temperature was decreased exponentially, $T_k = T_0^{\,1 - k/M}$, from $T_0$ to $T_M = 1$ over the first $M$ integration steps, after which sampling proceeded from the untempered posterior. We used $T_0 = 100$ and $M = 5\,000$ out of a total of $10\,000$ integration steps. Only samples drawn at $T = 1$ were used for analysis. Of these, the first $1000$ were discarded to allow for further equilibration. Separate integration time steps were used for the bead positions, the bead width, and the hit parameter. During annealing, each time step was scaled by $\sqrt{T_k/T}$ and adapted independently per group by Robbins–Monro stochastic approximation on $\log\Delta t$ \cite{robbins_stochastic_1951,andrieu_tutorial_2008}. The target for each was a fixed mean square energy error per parameter of a single integration step \cite{robnik_practical_2024}, set to correspond to a $3\%$ bias in the sampled variances.

\subsection*{Computational aspects}
Inserting the conditional likelihood, Eq.~\eqref{eq: conditional single-image likelihood without eta}, into Eq.~\eqref{eq: marginal single-image likelihood}, the integral over $I_0$ was solved analytically, yielding
\begin{equation} \label{eq: single-image likelihood without eta}
    P(\vec k_1, \dots, \vec k_n \,|\, \rho)
    \propto \int_0^1 \mathrm{d}\eta \, s \eta^{s-1} \int_{\mathrm{SO}(3)} \mathrm{d}\vec R\,\, A(\rho, \vec R, \eta)^{-n-\alpha} \prod_{i=1}^n I(\vec k_i; \rho, \vec R, \eta),
\end{equation}
where $A(\rho, \vec R, \eta) = \beta + \int_E \mathrm d \vec k \, p_\mathrm{d}(\vec k) I(\vec k; \rho, \vec R, \eta)$.
For calculating this likelihood and its gradient, the detector was internally represented on a polar grid, with $32$ uniformly spaced azimuthal points and $100$ radial ones. Photons were binned into these grid cells, and the integral over the Ewald sphere $E$ in $A$ was evaluated as weighted sums over these pixels. Within each pixel, $\lvert\hat\rho\rvert^2$ was averaged using a $2 \times 2$ point Gauss--Legendre quadrature in polar and azimuthal angle.
The integral over $\mathrm{SO}(3)$ was factorized into the beam direction and the rotation about the beam axis, combining a Lebedev grid on $S^2$ with a uniform grid on $S^1$ \cite{graf_sampling_2009}, consisting of $194 \times 32 = 13888$ base points \cite{schultze_bayesian_2024,schultze_structure_2025}.
The integral over $\eta$ was approximated using Gauss-Jacobi quadrature \cite{hale_fast_2013}, which already converged to within machine precision using only $5$ base points.
The resulting discretized likelihood and its gradients were evaluated using explicitly written forward and backpropagation kernels, which are available as part of our software \cite{schultze_nphotonsjl_2026-allversions}, following the approach described before \cite{schultze_structure_2025}.

\subsection*{Rotational alignment and resolution estimate}
Each posterior sample was aligned to the reference structure by numerically minimizing the symmetric Chamfer distance
\begin{equation}
    d(\vec y_{1..n}, \vec y'_{1..m}) = \frac1n \sum_{i=1}^n \min_{j=1}^m\, {\lVert\vec y_i - \vec y_j'\rVert}^2 + \frac1m \sum_{j=1}^m \min_{i=1}^n\, {\lVert\vec y_i - \vec y_j'\rVert}^2
\end{equation}
over all rotations and reflections in $\mathrm{O}(3)$, where $\vec y_{1..n}$ are the Gaussian bead positions of the sample and $\vec y'_{1..m}$ the heavy atom positions of the reference.
The resolution of the obtained electron densities was estimated using Fourier shell correlations~\cite{van_heel_fourier_2005},
\begin{equation}
    \mathrm{FSC}(k, \rho_1, \rho_2) = \frac{\int_{\lVert\vec k\rVert = k} \overline{\hat\rho_1(\vec k)}\hat\rho_2(\vec k)\,\mathrm d\vec k}{\sqrt{\int_{\lVert\vec k\rVert = k} |\hat\rho_1(\vec k)|^2\,\mathrm d\vec k}\sqrt{\int_{\lVert\vec k\rVert = k} |\hat\rho_2(\vec k)|^2\,\mathrm d\vec k}}\,,
\end{equation}
where $k$ is the radius of the Fourier shell.
FSC curves were calculated between each aligned posterior sample and the reference.
The resolution was determined as $2\pi/k_\mathrm{FSC}$, where $k_\mathrm{FSC}$ is the Fourier shell radius at which the FSC curve drops below $0.5$.

\subsection*{Scaling analysis}
Runs were performed for hit-rate parameters $s \in \{0.01, 0.02, 0.05, 0.1, 0.2, 0.5, 1\}$ and numbers of images $N_\mathrm{images} \in \{1, 2, 5\} \times 10^k$ from $10$ to $10^7$, excluding combinations with $s \, N_\mathrm{images} > 10^6$ (which reach the relevant resolutions already at fewer images) to save computational resources. 
For each $s$, three independent sets of $10^7$ images were generated, and the runs with fewer images used the first $N_\mathrm{images}$ images of each set.
Due to hardware failures, two of these runs, at $s = 0.01$ and $s = 0.02$ with $10^7$ images, did not complete, such that only two runs were available for these combinations.
For each hit-rate parameter $s$, the FSC resolution was linearly interpolated as a function of $\log_{10} N_\mathrm{hits}$ and compared to the corresponding curve for $s = 1$.
For each $s$, the relative number of hits required to reach the same resolution as for $s = 1$ was determined as the factor by which its resolution curve had to be shifted along $N_\mathrm{hits}$ to best match the one for $s = 1$ (least squares, logarithmic scale).
For both curves, one run was drawn at random for each value of $s$ and number of images, and this was repeated $100$ times; reported are the mean and standard deviation of the resulting factors.

\section*{Data Availability}
We have implemented our method in the Julia programming language \cite{bezanson_julia_2017,schultze_nphotonsjl_2026-allversions}. The source code underlying this study is available in Zenodo at \href{http://dx.doi.org/10.5281/zenodo.24158430}{doi:10.5281/zenodo.24158430}. The setup scripts for the runs used here are available as Supporting Information.

\section*{Supporting Information}
Setup scripts for all simulation runs, including image generation and sampling parameters (ZIP).

\section*{Acknowledgments}
We thank Henry Chapman for discussions that made us aware of the challenges and high relevance of hit selection.
An AI assistant was used for language editing and for assistance with programming.

\section*{Funding Sources}
This work was financially supported by the Deutsche Forschungsgemeinschaft (DFG, German Research Foundation) - CRC 1456/1 - 432680300.

\printbibliography

\end{document}